\documentclass[conference,letterpaper,10pt]{IEEEtran}
\usepackage[T1]{fontenc}
\usepackage{cite,amsmath,amssymb,amsthm,graphicx,xcolor,tikz,microtype,capt-of,booktabs}
\usetikzlibrary{arrows.meta,positioning,calc}
\usepackage{flushend}
\usepackage[hidelinks]{hyperref}
\hypersetup{pdftitle={Fast Failover Face Routing with Virtual Routers},pdfauthor={Stephanie Althoff and Klaus-Tycho Foerster}}
\newtheorem{theorem}{Theorem}
\newtheorem{proposition}[theorem]{Proposition}

\newtheorem{corollary}[theorem]{Corollary}
\newcommand{\dist}{\operatorname{dist}}

\definecolor{routeblue}{RGB}{22,76,112}
\definecolor{mutedgray}{RGB}{95,95,95}
\tikzset{vertex/.style={circle,draw,fill=white,inner sep=1.3pt,minimum size=4.5mm,font=\footnotesize},terminal/.style={vertex,very thick},physical/.style={line width=.7pt},protected/.style={line width=1.5pt,routeblue},virtual/.style={dashed,line width=.7pt,mutedgray}}
\title{Fast Failover Face Routing with Virtual Routers}
\author{\IEEEauthorblockN{Stephanie Althoff and Klaus-Tycho Foerster}
\IEEEauthorblockA{TU Dortmund}}
\begin{document}
\maketitle
\pagestyle{plain}\thispagestyle{plain}
\begin{abstract}
Two backup paths can both break and still leave a route to the destination. Can routers join the surviving pieces without changing the packet? We divide a route into stages whose gateways share a face in a network drawing. The packet follows the face boundary. Under fixed bidirectional failures detected at both ends, it arrives exactly when every installed stage still connects its gateways. Every minimal support for three link-disjoint gateway paths admits such a drawing. Four paths can prevent it. Splitting routers into logical copies lets us keep prescribed paths. Destination-based rules serve more demands under a shared router budget, suggesting a hybrid that reserves face routing for selected crossings. Across 528 graphs at 10\% link loss, the unsplit face-routing scheme missed 0.04\% of reachable trials without a hop cutoff, compared with 1.99\% for the strongest evaluated baseline.
\end{abstract}

\section{Introduction}
\subsection{Motivation}
A network can retain a route that none of its backup paths can use from end to end. Consider two link-disjoint paths that meet at a router. A link fails before the intersection on the first path and after it on the second. The surviving prefix of the second path and suffix of the first still form a route. The router where they meet may see neither failure. Which turn should it have installed before either occurred?

Multiple failures are relevant even on a single backbone: in Sprint, nearly 30\% of unplanned IP-link failures belonged to events affecting multiple links~\cite{markopoulou2008}. IP fast reroute enables an immediate local response~\cite{rfc5714}. A packet returning from a failed excursion enters on a different port, so the router can make a different choice even when its forwarding state and the packet header remain unchanged.

The design problem arises at two scales. For one demand, a controller would like to know whether the rules use every connection that survives on the chosen links. Across demands, the controller must also decide whether these rules can coexist at the same router. Improvements at the first scale need not carry over to the second.

\subsection{Background}
Path splicing records tree choices in the packet~\cite{motiwala2008splicing}. Static rules can instead use the incoming port as evidence of a remote failure~\cite{wang2007fifr,yang2014}. SquareOne retries disjoint paths at the source~\cite{casa2019}; Multiple Trees adds branches for detours~\cite{schweiger2021}. Face routing gives a stronger guarantee on a restricted topology: if two terminals share a face, a walk finds a surviving connection between them~\cite{foerster2021}.

Destination-rooted structures let different sources share rules. DetCirc cycles among arborescences~\cite{chiesa2017}, Bonsai selects low-stretch trees~\cite{bonsai2019}, and Grafting adds unused arcs~\cite{grafting2021}. Perfect Routing Arborescences (PRA) provide each source with as many arc-disjoint routes to the root as its local connectivity permits~\cite{babarczi2026}.

\subsection{Our Approach}
The routers separating a source from its destination occur in the same order on every simple route. Together with the endpoints they form the gateways of successive stages. CoF-Block seeks a drawing of each block in which its gateways bound a common face. Such a drawing determines the port order and protects every surviving connection in the block. When backup paths are prescribed, CoFacial routing (CoF) assigns ports at a shared router to logical copies. A merge permits additional turns if the gateways still share a face. Both operations take place when the controller constructs the rules.

\subsection{Contributions}
We prove an exact delivery criterion. A packet following the marked walk reaches its destination if and only if the two gateways of every installed stage remain connected in that stage. For a stage with logical copies, this test includes the port assignment to the copies. If CoF-Block retains every block in full, the test reduces to connectivity between the physical endpoints. We also bound the number of transmissions before the packet reaches its destination or exhausts its choices.

The distinction between choosing links and choosing turns has a structural consequence. Every inclusion-minimal subgraph supporting three link-disjoint gateway paths admits a common gateway face. Four paths already suffice to obstruct such a drawing. CoF-Block can replace a packing to obtain a common face. A controller required to keep particular paths lacks that freedom. Splitting preserves the paths, and merging copies determines where packets can turn between them.

The evaluation isolates the two design choices. Across more than a million ordered demands on 528 graphs, CoF-Block retained the full disjoint-path count at every tested gateway pair. On prescribed links, merging logical copies recovered 47.86\% of previously missed reachable trials at half link loss and preserved every earlier delivery. On the Topology Zoo, 78.69\% of demands obtained protection against every connectivity-preserving failure set in isolation. Under ID-order admission, 4,096 matches and 200 buckets per router sufficed to give 23.65\% of demands that same guarantee simultaneously. This gap motivates selective installation. Demands that enter and leave a block through the same two gateways can share the repair for that crossing while retaining ordinary destination-based forwarding elsewhere.

\twocolumn[{\begin{minipage}{\textwidth}
\section{Organization}\label{sec:organization}
Figure~\ref{fig:reader-guide} follows a demand from the choice of backup paths to the service obtained after a failure. Section~\ref{sec:related} compares the information available to earlier schemes. Section~\ref{sec:discussion} discusses how forwarding state limits the set of destinations a router can protect.

\begin{center}
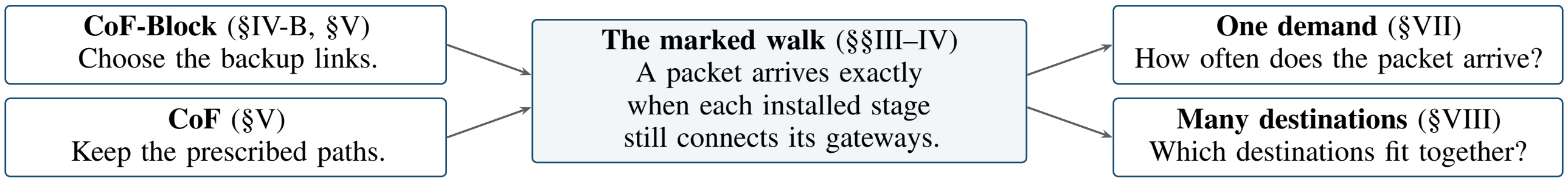

\begin{tikzpicture}[
  guide/.style={draw=routeblue,rounded corners=1.5pt,line width=.5pt,inner xsep=5pt,inner ysep=3pt,align=center,font=\small},
  guide arrow/.style={-{Stealth[length=3.5pt]},draw=mutedgray,line width=.65pt}]
\node[guide,text width=.245\textwidth] (physical) at (0,0)
  {\textbf{CoF-Block} (\S\ref{sec:path-packing}, \S\ref{sec:virtual-constructions})\\Choose the backup links.};
\node[guide,text width=.245\textwidth,below=4pt of physical] (cof)
  {\textbf{CoF} (\S\ref{sec:virtual-constructions})\\Keep the prescribed paths.};
\node[guide,fill=routeblue!5,text width=.277\textwidth] (walk)
  at ([xshift=.332\textwidth]$(physical.center)!.5!(cof.center)$)
  {\textbf{The marked walk} (\S\S\ref{sec:model}--\ref{sec:virtual-routers})\\A packet arrives exactly when each installed stage still connects its gateways.};
\node[guide,text width=.25\textwidth] (one) at ([xshift=.667\textwidth]physical.center)
  {\textbf{One demand} (\S\ref{sec:zoo})\\How often does the packet arrive?};
\node[guide,text width=.25\textwidth] (many) at ([xshift=.667\textwidth]cof.center)
  {\textbf{Many destinations} (\S\ref{sec:deployment})\\Which destinations fit together?};
\draw[guide arrow] (physical.east) -- ([yshift=5pt]walk.west);
\draw[guide arrow] (cof.east) -- ([yshift=-5pt]walk.west);
\draw[guide arrow] ([yshift=5pt]walk.east) -- (one.west);
\draw[guide arrow] ([yshift=-5pt]walk.east) -- (many.west);
\end{tikzpicture}
\captionof{figure}{Reader's guide. Both constructions use the same local forwarding rule. The evaluation first gives each demand its own installation, then admits destinations under a shared budget at each router.}\label{fig:reader-guide}
\end{center}
\end{minipage}}]

\section{Local forwarding and router copies}\label{sec:model}
We follow one packet from source $s$ to destination $t$ in a finite, simple, undirected network $G$. Each link traversal costs one hop, including a return along the same link. A set $F$ of physical links fails in both directions before injection. Both ends know the status of their link. The failures and the installed rules stay fixed throughout the walk. A transit router outage withdraws all its incident links. Failures or restorations during the walk~\cite{dai2025dynamic} and changes of installation fall outside this model.

The controller knows $G$ at installation time. A router selects a row by the packet's original endpoints and incoming physical port, using a separate row at injection. It forwards on the first live port in that row. If none is live, it drops the packet. Reaching $t$ completes delivery. An OpenFlow fast-failover group implements the priority list with one watched port per bucket. To return on the incoming link, a bucket watches that port and outputs to \texttt{IN\_PORT}~\cite[Secs.~5.6, 5.12]{onf2015openflow135}.

\begin{figure}[!b]
\centering
\begin{tikzpicture}[
  turn/.style={-{Stealth[length=3.6pt,width=3.5pt]},draw=routeblue,line width=1.1pt},
  order/.style={-{Stealth[length=2.8pt,width=2.7pt]},draw=mutedgray,line width=.55pt},
  port/.style={fill=white,inner sep=.8pt,font=\small},
  annotation/.style={font=\footnotesize,inner sep=1pt}]
\node[annotation] at (.89,.95) {\textbf{(a) Separate copies}};
\foreach \offset/\topport/\bottomport/\nextstyle in {0/v/u/turn,1.78/w/y/order}{
  \begin{scope}[xshift=\offset cm]
    \draw[\nextstyle] (74:.52) arc[start angle=74,end angle=-73,radius=.52];
    \draw[order] (-106:.52) arc[start angle=-106,end angle=-253,radius=.52];
    \node[port] at (90:.52) {$\topport$};
    \node[port] at (-90:.52) {$\bottomport$};
  \end{scope}
}
\node[annotation] at (.89,-.97) {Via $u$ back to source $a$};
\begin{scope}[xshift=5.04cm]
  \node[annotation] at (0,.95) {\textbf{(b) Merged copy}};
  \draw[turn] (75:.58) arc[start angle=75,end angle=15,radius=.58];
  \foreach \start/\finish in {-15/-75,-105/-165,-195/-255}
    \draw[order] (\start:.58) arc[start angle=\start,end angle=\finish,radius=.58];
  \foreach \angle/\name in {90/v,0/y,-90/w,180/u}
    \node[port] at (\angle:.58) {$\name$};
  \node[annotation] at (0,-.97) {Via $y$ to destination $b$};
\end{scope}
\end{tikzpicture}
\caption{Each ring gives the port order of one logical copy of $x$ on the paths $a,u,x,v,b$ and $a,w,x,y,b$. Only $aw$ and $vb$ have failed, so all four ports at $x$ are live. The thick arrow shows the first live port clockwise after the incoming port $v$.}
\label{fig:turn}
\end{figure}
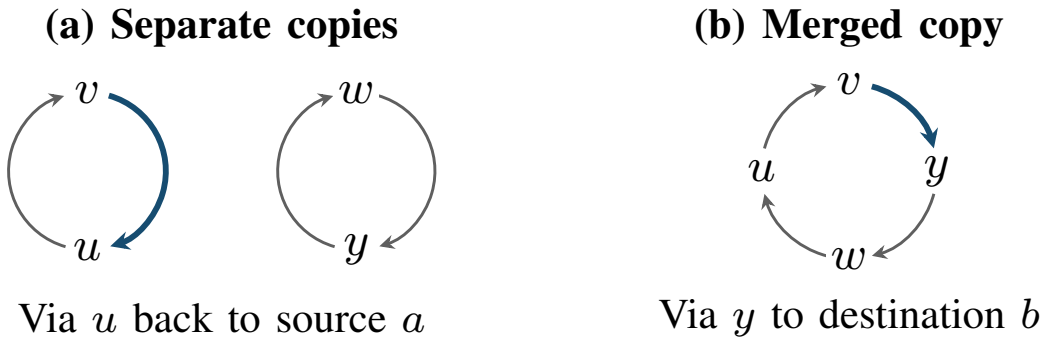

A logical copy is a group of ports at one physical router with its own forwarding rules. The two installed paths in Fig.~\ref{fig:turn} meet at router $x$. The full physical block also contains a route around $x$. With separate copies, the incoming port determines which of the two clockwise orders applies. After merging, all four ports belong to one order.

With $aw$ and $vb$ down, both walks start $a,u,x,v,x$. On the return from $v$, the split installation selects the output list $(u,v)$. The packet takes $u$, returns to $a$ and stops. In the merged installation the same arrival selects $(y,w,u,v)$. The packet takes $y$ and reaches $b$ in six hops, joining the intact prefix of one path to the intact suffix of the other.

The endpoints remain \emph{physically connected} if there is a path in $G-F$. They remain \emph{virtually connected} if a path survives using the retained links and the turns permitted by the copies. For a delivered packet, residual stretch is its number of physical transmissions, including returns, divided by the shortest distance in $G-F$. A successful walk can exceed a given hop limit.

\section{When does the marked walk deliver?}\label{sec:virtual-routers}
\subsection{Gateway stages and the entry mark}\label{sec:cofacial}
The delivery question can be answered one stage at a time. Every simple $s$--$t$ path visits the same separating routers in the same order. These routers, together with $s$ and $t$, are the gateways between which we install forwarding rules. The stages follow the blocks on the $s$--$t$ path in the block-cut tree of $G$, counting each bridge as a block. Denote the gateways of block $B_i$ by $a_i,b_i$, where $b_i=a_{i+1}$. Off-chain blocks cannot bypass a gateway. This decomposition also permits independent choices of forwarding rules between consecutive gateways~\cite[full version, Sec.~6.2]{bentert2026}.

A plane drawing divides the plane into regions called faces, including the exterior. The gateways are \emph{cofacial} if they lie on the boundary of the same face. A stage is a connected plane graph with cofacial gateways. The drawing orders the ports clockwise at each router. On arrival, a transit router scans clockwise from its incoming port, considering that port last. Skipping the ports of failed links gives the next edge on the surviving face boundary. A bridge of the surviving component appears twice on its face boundary, once in each direction.

At installation, the controller \emph{marks} the corner on the common face just before the first port $q_1$ in the entry gateway's clockwise order. On injection the gateway scans $q_1,\ldots,q_d$. On a return through $q_j$ it scans only the remaining ports $q_{j+1},\ldots,q_d$. Reaching the exit begins the next stage. A port from the preceding block selects the full launch list, while a port from within the new block selects the appropriate suffix. The original endpoints and the incoming port suffice for both lookups.

\begin{figure}[!b]
\centering
\begin{minipage}[c]{.53\columnwidth}
\centering
\begin{tikzpicture}[x=1.0cm,y=.95cm,
 r/.style={circle,draw,fill=white,inner sep=1pt,minimum size=4.5mm,font=\small},
 gw/.style={r,very thick,draw=routeblue}, tag/.style={midway,fill=white,inner sep=.35pt,font=\scriptsize}]
\node[r] (s) at (0,0) {$s$};
\node[r] (p) at (.75,.93) {$p$};
\node[gw] (g) at (1.53,0) {$g$};
\node[r] (u) at (2.58,.74) {$u$};
\node[r] (v) at (2.58,-.74) {$v$};
\node[r] (t) at (3.60,0) {$t$};
\draw (s)--(p)--(g)--(s);
\draw (g)--(u) (g)--(v)--(t);
\draw[dashed,mutedgray] (u)--node[tag] {$\times$}(t);
\end{tikzpicture}
\end{minipage}\hfill
\begin{minipage}[c]{.45\columnwidth}
\centering\footnotesize
\setlength{\tabcolsep}{2.5pt}
\begin{tabular}{@{}ll@{}}
\toprule
\multicolumn{2}{c}{Fixed mark before port $u$}\\
Arrival at $g$ & Try in order\\
\midrule
$s$ or $p$ & $u$, then $v$\\
$u$ & $v$\\
$v$ & Empty (drop)\\
\bottomrule
\end{tabular}
\end{minipage}
\caption{The incoming port selects a fixed row at $g$. With $ut$ down, a return from $u$ selects $v$, giving $g,u,g,v,t$ if $vt$ is live. If $vt$ also fails before injection, the return from $v$ selects the empty row.}
\label{fig:gateway-handoff}
\end{figure}

Throughout Fig.~\ref{fig:gateway-handoff}, the outgoing ports $gu$ and $gv$ at the gateway stay live. The incoming port alone distinguishes a handoff from the first stage, a retry after returning from $u$, and exhaustion after returning from $v$.

\begin{proposition}[Marked face walk]\label{prop:cofacial}
Fix the failed links $F$ of a cofacial stage $J$ and let $K$ be the surviving component of its entry $a$. The marked walk terminates. It reaches the exit $b$ exactly when $K$ contains $b$. It takes at most $2|E(K)|$ hops, and on delivery at most $2|E(K)|-\dist_{J-F}(a,b)$.
\end{proposition}
To see the role of the mark, imagine drawing a temporary path from the entry corner to the exit through their common face. The walk starts on one side of this path. Whenever the gateways remain connected, the two sides of the temporary path belong to different faces, so the walk meets the exit before crossing the mark. When the gateways are separated, exhausting the suffix ends the walk. The temporary path occupies no physical port.

For four disjoint 11-link paths, three failures next to the exit can force three unsuccessful 20-hop excursions before a packet takes the intact 11-hop path. The resulting 71 hops attain the delivery bound. A successful local repair can thus miss a hop limit even when the surviving distance is short.

\subsection{Choosing between a physical stage and router copies}\label{sec:path-packing}
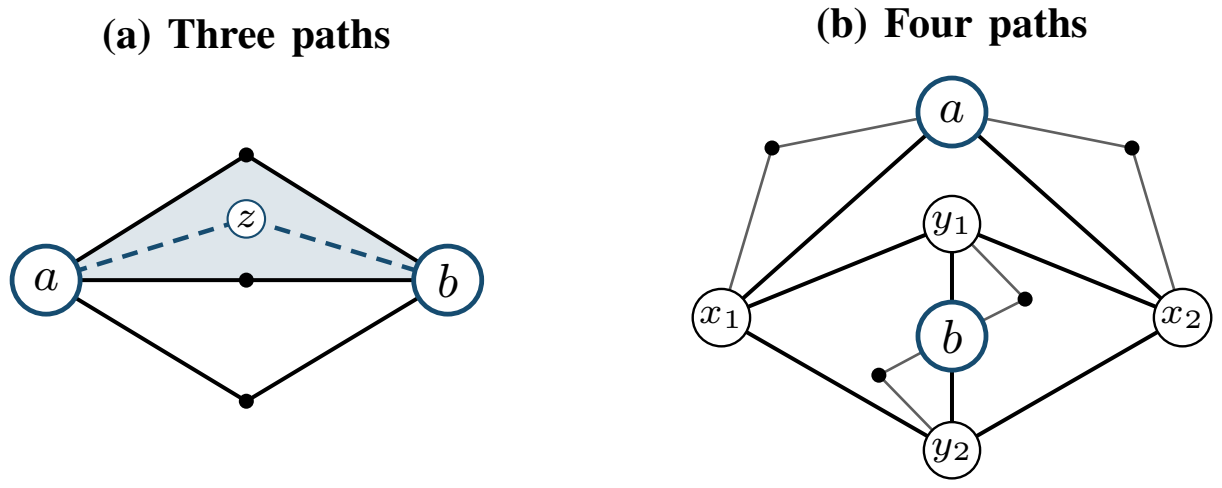
\begin{figure}[!ht]
\centering
\begin{tikzpicture}[
  font=\footnotesize,
  gate/.style={circle,draw=routeblue,line width=.9pt,fill=white,minimum size=4.5mm,inner sep=.3pt,font=\small},
  internal/.style={circle,fill=white,draw=black,line width=.45pt,inner sep=.55pt,font=\scriptsize},
  dot/.style={circle,fill=black,inner sep=1.0pt},
  test/.style={draw=routeblue,densely dashed,line width=.85pt},
  edge/.style={line width=.75pt},
  extra/.style={draw=mutedgray,line width=.5pt}]
\begin{scope}[x=.77cm,y=.9cm]
 \node at (1.72,1.78){\textbf{(a) Three paths}};
 \coordinate (a) at (0,0);\coordinate (b) at (3.45,0);
 \coordinate (p) at (1.72,.92);\coordinate (m) at (1.72,0);\coordinate (q) at (1.72,-.89);
 \coordinate (z) at (1.72,.45);
 \fill[routeblue!14] (a)--(p)--(b)--(m)--cycle;
 \draw[edge] (a)--(p)--(b) (a)--(m)--(b) (a)--(q)--(b);
 \draw[test] (a)--(z)--(b);
 \node[dot] at (p){};\node[dot] at (m){};\node[dot] at (q){};
 \node[circle,draw=routeblue,fill=white,inner sep=.7pt,font=\scriptsize] at (z){\(z\)};
 \node[gate] at (a){\(a\)};\node[gate] at (b){\(b\)};
\end{scope}
\begin{scope}[shift={(4.38cm,-.35cm)},x=.62cm,y=.68cm]
 \coordinate (s) at (2.6,2.15);
 \coordinate (x1) at (.14,.15);\coordinate (x2) at (5.06,.15);
 \coordinate (y1) at (2.6,1.06);\coordinate (y2) at (2.6,-1.14);
 \coordinate (t) at (2.6,-.03);
 \node at (2.6,2.98){\textbf{(b) Four paths}};
 \draw[edge] (s)--(x1) (s)--(x2) (y1)--(t)--(y2)
             (x1)--(y1)--(x2)--(y2)--cycle;
 \draw[extra] (s)--(.68,1.80) node[dot]{} --(x1)
              (s)--(4.52,1.80) node[dot]{} --(x2)
              (y1)--(3.38,.33) node[dot]{} --(t)
              (y2)--(1.82,-.41) node[dot]{} --(t);
 \node[gate] at (s){\(a\)};\node[gate] at (t){\(b\)};
 \foreach \j in {1,2}{
  \node[internal] at (x\j){\(x_\j\)};
  \node[internal] at (y\j){\(y_\j\)};}
\end{scope}
\end{tikzpicture}
\caption{Testing for a common gateway face. (a) The temporary path $a,z,b$ fits inside the shaded face. (b) The thin two-link detours increase the number of link-disjoint gateway paths from two to four. The heavy edges form $K_{3,3}$ minus $ab$. Adding $a,z,b$ completes a subdivision of $K_{3,3}$, so no embedding puts $a$ and $b$ on one face.}
\label{fig:common-face-test}
\end{figure}

Join the gateways of the full block by a temporary path through a new vertex $z$ (Fig.~\ref{fig:common-face-test}(a)). The augmented graph is planar exactly when the original block admits a drawing with both gateways on one face.

\begin{proposition}[Coverage by unsplit stages]\label{prop:chain}
One unsplit physical stage per chain block, using only its marked face rule, can deliver for every set of failures preserving physical $s$--$t$ connectivity exactly when every chain block admits a plane embedding with cofacial gateways.
\end{proposition}
For any omitted edge of a biconnected block, choose a simple gateway path through that edge. If every link outside this path in the block fails, the gateways remain physically connected, but the installed stage cannot cross the block. Other local forwarding schemes have different constraints~\cite{dai2023,foerster2022price}.

If the full block fails the test, a smaller stage may still retain the desired number of paths. Let $U$ be an inclusion-minimal subgraph supporting $k\geq 1$ edge-disjoint gateway paths.

\begin{theorem}[Unsplit path packings]\label{thm:packing}
Every such $U$ is planar for $k\le4$. For $k\le3$ it admits a plane embedding with cofacial gateways. Both thresholds are sharp.
\end{theorem}
Here $k$ counts retained paths. Figure~\ref{fig:common-face-test}(b) shows the obstruction at four. Corollary~\ref{cor:two-links} gives the resulting two-failure guarantee under its block hypotheses.

\emph{Proof idea.} Orient the packed paths toward the exit. Minimality makes their unit flow cover every edge and forbids a directed cycle, since cancelling it would preserve all $k$ units. Exactly $k$ edges therefore cross each proper nonempty prefix of a topological order. In a subdivision of $K_{3,3}$, at least five edges cross the cut after the third branch vertex. For $K_5$, at least six cross after the second. Kuratowski's theorem gives planarity for $k\le4$. Insert the internal vertex of the temporary gateway path immediately after the entry in this order. Each proper nonempty prefix then crosses one extra edge. For $k\le3$, the augmented cuts thus have size at most four. The same argument gives a planar drawing, and removing the temporary path leaves both gateways on one face. Adding the gateway edge $ab$ to the four-path example in Fig.~\ref{fig:common-face-test}(b) gives a nonplanar five-path example.

\begin{corollary}[Two failures on a block chain]\label{cor:two-links}
If each chain block is a bridge, admits cofacial gateways, or contains three edge-disjoint gateway paths, then one physical marked stage per block suffices for every set of at most two failed links preserving physical terminal connectivity.
\end{corollary}
In the last case retain three paths in the cofacial embedding of Theorem~\ref{thm:packing}. Two failures leave one of them intact. Splitting removes the upper limit on how many disjoint paths a stage can always retain.

\subsection{Certifying the virtual stage}
A maximum packing in block $B_i$ contains $k_i=\lambda_{B_i}(a_i,b_i)$ link-disjoint paths between its gateways. To keep all these paths, give each interior occurrence of a router its own vertex and keep one copy of each gateway. The paths can now be drawn side by side, with both gateways on a common face for every $k_i$. Splitting vertices to obtain planar graphs is a classical operation~\cite{eppstein2018split}. The forwarding constraint here is that every virtual edge must use a distinct physical link. A physical incoming port then determines one copy, even at a router common to several paths. Figure~\ref{fig:turn}(a) shows the port groups at $x$ in the initial \emph{split core} for two paths.

Growing and merging this core may re-embed the stage and change the launch order. The controller accepts a result only if its gateway paths, physical link assignments and port rotations meet the following checks.
\begin{itemize}
\item The stage contains $k_i$ link-disjoint virtual gateway paths and the physical block has a gateway cut of size $k_i$. Each virtual edge maps to a distinct physical link with the stated endpoints. Each gateway occurs once.
\item At every copy, the rotation lists its ports once. Traversing consecutive ports enumerates the facial walks. For a connected rotation system, $|V|-|E|+f=2$ with $f$ facial walks certifies a plane embedding~\cite[Sec.~2]{grosstucker2021embeddings}. The walk starting at the marked corner must contain the exit.
\item Translating the rotations and the marked entry suffixes to physical ports must reproduce the forwarding rows. An arrival from the preceding block must select the next block's launch row. A packing certificate alone cannot detect a wrongly ordered output at a router.
\end{itemize}

\begin{figure}[!ht]
\centering
\begin{tikzpicture}[
  x=.78cm,y=.72cm,
  router/.style={circle,draw,fill=white,line width=.45pt,
    minimum size=3.45mm,inner sep=.15pt,font=\footnotesize},
  omitted/.style={densely dotted,line width=.8pt},
  live path/.style={routeblue,line width=1.35pt},
  failure/.style={inner sep=.15pt,fill=white,font=\footnotesize\bfseries}]
\foreach \panel/\offset in {a/0,b/4.42cm}{
  \begin{scope}[xshift=\offset]
    \coordinate (s) at (0,0);
    \coordinate (u) at (1,.64); \coordinate (v) at (1,-.64);
    \coordinate (g) at (2,0);
    \coordinate (p) at (3,.64); \coordinate (q) at (3,-.64);
    \coordinate (t) at (4,0);
    \draw[physical] (s)--(u)--(g)--(v)--cycle (g)--(p)--(t)--(q)--cycle;
    \def\firstpanel{a}
    \ifx\panel\firstpanel
      \node[font=\footnotesize] at (2,1.30) {\textbf{(a)} One failure per stage};
      \draw[omitted] (u)--(v);
      \draw[live path] (s)--(v)--(g)--(q)--(t);
      \node[failure] at ($(p)!.5!(t)$) {$\times$};
    \else
      \node[font=\footnotesize] at (2,1.30) {\textbf{(b)} Both in the first stage};
      \draw[live path] (s)--(u) (v)--(g)--(p)--(t);
      \draw[live path,densely dotted] (u)--(v);
      \node[failure] at ($(s)!.5!(v)$) {$\times$};
    \fi
    \node[failure] at ($(u)!.5!(g)$) {$\times$};
    \foreach \r in {s,u,v,g,p,q,t}{\node[router] at (\r) {$\r$};}
  \end{scope}}
\end{tikzpicture}
\caption{The example installs the two paths in each block. CoF-Block would also retain the dotted link $uv$ in this graph. Both $G$ and the illustrated support $H$ have $s$--$t$ edge connectivity two. Crosses mark failures. In (a) the thick path survives in $H$. In (b) every surviving $s$--$t$ path uses $uv$, and the walk in $H$ stops before reaching $g$.}
\label{fig:stage-failures}
\end{figure}
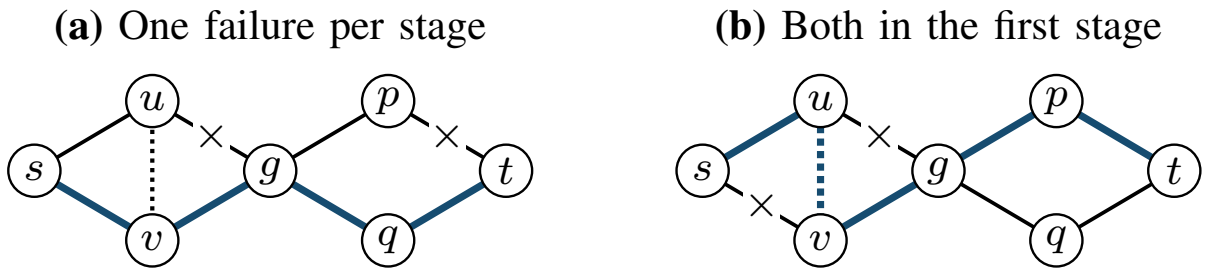

\begin{theorem}[Virtual connectivity and delivery]\label{thm:virtual-connectivity}
Let $H$ be the chain of certified virtual stages with marked rows and gateway handoffs only, and $R$ the physical links represented in $H$. Then $\lambda_H(s,t)=\lambda_G(s,t)=k=\min_i k_i$. For every fixed set $F$ of failed physical links, delete their virtual edges to obtain $H-F$. The packet delivers exactly when $H-F$ connects $s,t$, in particular whenever $|F|<k$. It delivers or stops within $2|R\setminus F|$ physical hops. On delivery the bound is $2|R\setminus F|-\dist_{G-F}(s,t)$.
\end{theorem}
Each incoming port identifies one copy, and a failed physical link removes at most one virtual edge. Proposition~\ref{prop:cofacial} carries the packet to the next gateway exactly when the current stage still connects its gateways. A handoff starts the next stage and never revisits the preceding block. The stage hop bounds therefore add over disjoint link sets. On delivery, the surviving stage distances sum to at least $\dist_{G-F}(s,t)$, since their paths concatenate to a physical walk. Figure~\ref{fig:stage-failures} illustrates the distinction between physical and installed connectivity.

Lean~4.36.0 formalizes all eight results on finite labelled undirected graphs. Sphere rotations encode the embeddings. The forwarding proofs assume certified stages and fixed physical failures. For Theorem~\ref{thm:packing}, Lean constructs the embedding.

\emph{Cyclic entries.} With the same rotations and handoffs, marked and cyclic entries follow the same walk until delivery or exhaustion. Both drop if the entry has no live port. In Fig.~\ref{fig:gateway-handoff}, with $ut$ and $vt$ down, both walks follow $g,u,g,v,g$. On that last return the marked row is empty, while the cyclic row sends the packet through $u$ again. Under fixed failures such a restart repeats the stage walk. The successful-hop bound therefore carries over to cyclic entries, but termination on a miss requires marking.

\section{Compiling cofacial forwarding rules}\label{sec:virtual-constructions}
CoF-Block chooses links for an unsplit stage. CoF assigns ports to router copies to retain a prescribed packing. Both compile a drawing into local port priorities (Table~\ref{tab:variants}). CoF-Block first tests whether the gateways can share a face in the full block. If so, it keeps every link. Otherwise it tests a maximum packing of minimum total length. If the path union has no drawing with a common gateway face, it recomputes the packing from the opposite gateway. If both unions fail the test, exact search finds a shortest cofacial packing of the same size or reports that no such stage exists. Starting from the chosen packing, it scans the remaining links in increasing and decreasing endpoint order, retaining each link that preserves cofaciality. It keeps the larger of the two supports, breaking ties by the sorted link list.

To embed the support, the controller joins the gateways through a temporary vertex, tests planarity and removes the vertex. It tries both orientations and every entry corner to minimize the healthy walk in the resulting embedding. A \emph{complex} block is neither a bridge nor a simple cycle.

\begin{table}[tb]
\centering
\caption{Forwarding constructions and the stage entry rules used in the evaluation.}
\label{tab:variants}
{\footnotesize\setlength{\tabcolsep}{3pt}\renewcommand{\arraystretch}{1.08}
\begin{tabular*}{\columnwidth}{@{\extracolsep{\fill}}lp{.52\columnwidth}p{.235\columnwidth}@{}}
\toprule
Policy & Links, turns and rules installed & Entry rules tested\\
\midrule
CoF-Block & Keep the full block if its gateways can share a face. Otherwise grow a cofacial packing. & Marked\\
CoF & Grow the support and merge copies to permit turns between paths. & Cyclic, marked\\
CoF+ & Extend CoF with paths of unused links. The new walk can be longer. & Cyclic, marked\\
CoF-SP & Retain a shortest feasible primary during growth and merging (Theorem~\ref{thm:msp-optimum}). & Cyclic\\
CoF\(-\) & Share rows by gateway pair. Prefer a live exit in a complex block. & \raggedright Marked in complex blocks, shared rules on cycles\tabularnewline
\bottomrule
\end{tabular*}}
\end{table}

\subsection{CoF and the value of a merge}
For each ordered demand the controller applies the following procedure to each block, using the preceding exit to select the next block's launch row.
\begin{enumerate}
\item \emph{Choose the paths} by successive shortest augmentations of a unit-capacity flow. This gives a maximum packing of minimum total hop count. Decompose the final flow by breadth-first search in router-ID order. Order the paths by length, breaking ties by vertex sequence, and split their internal router occurrences.
\item \emph{Grow the stage} by scanning unused incident links in endpoint-ID order. Try endpoint copies in order of their identifiers, creating a copy for a previously unrepresented router. Keep the first assignment that preserves a common gateway face and distinct physical links.
\item \emph{Merge copies} of the same physical router, first trying all such identifications as a single batch. If the batch is infeasible, test pairs in physical-router and copy-ID order, restarting the pair scan after a successful merge. Each accepted merge retains the existing links and can expose new transitions between paths.
\item \emph{Compile the port lists} from the accepted rotation, one row per incoming port. At a virtual transit vertex each arrival uses a rotation of the same output list. On return to a stage entry, the cyclic row wraps around and the marked row scans only the remaining suffix. Check the packing, embedding and rows before installing.
\end{enumerate}
Every accepted merge preserves the old connections. A new drawing can nevertheless change the route followed when all links are live. The corner search minimizes the hop count for that drawing.

\begin{proposition}[Minimum cuts repaired by a merge]\label{prop:seed-merge-count}
Suppose an internal router lies on two paths of the bare split core. Its two copies can be merged while keeping the gateways on a common face. Under a minimum cut of the original core, the resulting stage delivers exactly when the two paths break on opposite sides of this router.
\end{proposition}
A minimum cut of the split core breaks each path once. The merge repairs the cut if the surviving prefix of one path meets the surviving suffix of the other. In Fig.~\ref{fig:turn} each path has two links on either side of $x$. The merge therefore repairs $2\cdot2+2\cdot2=8$ of the 16 cuts, four for each choice of which path supplies the prefix. The four priority lists at $x$ contain eight candidate outputs in total before the merge and sixteen afterward.

\subsection{Additional links and shared rules}
\emph{CoF+.} Starting from CoF, search for a simple path of at most eight unused physical links between copies of different routers. Its internal vertices receive fresh copies and must differ from both gateways. Accept the first path that preserves the common gateway face and places every new edge on the resulting virtual gateway block chain. Repeat on the remaining unused links. The addition preserves all former virtual connections, although the new rotation can lengthen a successful walk.
\begin{proposition}[Strict gain from an addition]\label{prop:productive-gain}
There is a fixed failure set on which CoF+ delivers and CoF misses exactly when an added link lies on the final virtual block chain between its stage gateways.
\end{proposition}
A link on a simple gateway path can be the sole remaining means of crossing an outage. A branch attached at a single articulation cannot have this effect. Thus a block decomposition identifies potentially useful additions before enumerating failures. How often they help is an empirical question.

\emph{CoF\(-\).} For each ordered gateway pair choose a maximum packing of minimum total length. Mark its shortest member, breaking ties by vertex sequence, and permit only merges that keep the primary exposed on the marked face. Multiple demands using the same ordered gateways can then share rows. In a complex block an active copy takes a live physical link directly to the exit if available. This link is packed, since an unused exit link would shorten a packed path through its router. Until a shortcut is taken the packet uses the marked rows. Taking the shortcut completes the stage and the next gateway accepts the arrival. It can therefore recover additional connections across copies.

Bridge and simple-cycle rows in the shared implementation depend on the destination. A bridge has one output. On a cycle, launch in the preferred direction, continue away from the input, and reverse at a failed link. With at most one cycle link down this reaches the exit from one side or the other. A cycle stage has cut size two, so the shortcut, sharing and cycle rules together retain the $k-1$ guarantee. Two failed links can isolate the exit and leave the packet circulating in its component. This is why the termination part of Theorem~\ref{thm:virtual-connectivity} is stated for marked rows and handoffs only.

\subsection{The healthy primary}
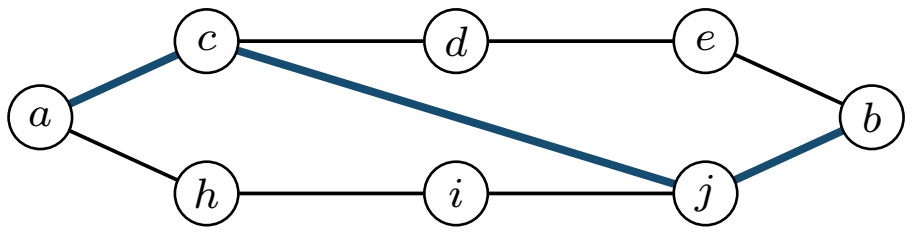
\begin{figure}[!ht]
\centering
\begin{tikzpicture}[x=1.00cm,y=.73cm,
  router/.style={circle,draw,fill=white,minimum size=4.2mm,
    inner sep=.35pt,line width=.5pt,font=\footnotesize}]
\coordinate (a) at (0,0);  \coordinate (b) at (5.5,0);
\coordinate (c) at (1.1,.69); \coordinate (d) at (2.75,.69); \coordinate (e) at (4.4,.69);
\coordinate (h) at (1.1,-.69); \coordinate (i) at (2.75,-.69); \coordinate (j) at (4.4,-.69);
\draw[physical] (a)--(c)--(d)--(e)--(b) (a)--(h)--(i)--(j)--(b);
\draw[protected] (a)--(c)--(j)--(b);
\foreach \r in {a,b,c,d,e,h,i,j}{\node[router] at (\r) {$\r$};}
\end{tikzpicture}
\caption{All links are live. The three-hop primary $a,c,j,b$ (thick) uses the first link of the upper branch and the last of the lower, leaving no edge-disjoint backup. The four-hop primary $a,c,d,e,b$ leaves the backup $a,h,i,j,b$ available.}
\label{fig:healthy-primary}
\end{figure}

CoF-SP chooses a shortest primary that leaves $k_i-1$ link-disjoint backups (Fig.~\ref{fig:healthy-primary}). For a candidate $P$, a unit-capacity flow test on $B_i-E(P)$ decides whether that many backups remain. Starting from a feasible primary, test shorter candidates in order of increasing length and mark a shortest feasible one. Growth and merging must preserve this path as the healthy walk.

\begin{theorem}[Optimal healthy route]\label{thm:msp-optimum}
Write $L_i^*$ for the shortest feasible primary length in block $B_i$. With exact searches CoF-SP minimizes healthy hops, attaining $\sum_i L_i^*$ among constructions with the same stages, marked-face forwarding in the healthy case, no off-support shortcuts, distinct physical links for virtual edges, and a maximum gateway packing in each stage.
\end{theorem}
\emph{Proof idea.} Erase loops from the healthy face walk to obtain a simple boundary path $Q$. The dual of an inclusion-minimal gateway cut is a simple cycle with at most two edges incident to the marked face's dual vertex. Since $Q$ crosses the cut an odd number of times, it crosses exactly once~\cite{ford1956flow}. Deleting $Q$ therefore leaves $k_i-1$ edge-disjoint backups. Projecting the paths to distinct physical links and erasing loops yields a feasible primary, so the healthy walk costs at least $L_i^*$ hops. Marking a shortest feasible primary attains the bound in each stage.

An exact search may enumerate exponentially many paths. We accept a primary in the evaluation only after certifying that no shorter feasible one exists.

\section{Relation to prior routing schemes}\label{sec:related}
\subsection{Finding a route with local information}
Geometric routing uses compass directions~\cite{kranakis1999compass}, faces of a planar subgraph~\cite{bose2001}, or a switch from greedy forwarding to perimeter traversal~\cite{karp2000gpsr}. Foerster et al.~\cite{foerster2021} established header-free failover for terminals on a common physical face. We test this condition block by block. Where it fails, one may retain a smaller physical support or split routers to preserve a prescribed packing (Section~\ref{sec:physical-census}).

Data-plane recovery schemes differ in what they preinstall, which failures a router observes, and what information travels with the packet~\cite{chiesa2021survey}. Here each router examines only the original endpoint identifiers, its incoming port and the liveness of its own links. Destination-specific maximally redundant trees steer packets onto a red or blue backup after a single link or router failure. Braun et al.~\cite{braun2018dmrt} evaluate backup length, state and required capacity. Packet Re-cycling uses a header bit for single-link repair~\cite{lor2010recycling}. Path splicing puts tree choices in the header~\cite{motiwala2008splicing}. A surviving path in a union of destination trees still requires a sequence of choices that reaches it~\cite{erlebach2009splicing}. TI-LFA installs segment lists for protected links, nodes or shared-risk groups~\cite{rfc9855}. Keep Forwarding selects a priority list from the incoming port under multiple failures~\cite{yang2014}. In CoF, that port also determines which copy's links are available at a shared router.

\subsection{Protection, lookup keys, and forwarding state}
Table~\ref{tab:prior-algorithms} shows which schemes build rules for each ordered pair and which share rules across sources. SquareOne retries paths at the source~\cite{casa2019}. Multiple Trees can also join a tree below its root~\cite{schweiger2021}. OneTreeCheckpoint~\cite{karamoussanlis2024} preserves the last disjoint path under its packing conditions. Our staged implementation builds the stages independently and marks the active phase. It can miss an intact path that the published construction protects.

\begin{table}[tb]
\centering
\caption{Forwarding choices in the evaluated schemes. Rules built for destination $t$ are shared across sources. In CoF, the incoming port selects the copy at a split router.}
\label{tab:prior-algorithms}
{\small\setlength{\tabcolsep}{0pt}
\begin{tabular}{@{}p{.269\columnwidth}@{\hspace{.021\columnwidth}}p{.219\columnwidth}@{\hspace{.026\columnwidth}}p{.465\columnwidth}@{}}
\toprule
\raggedright Scheme & \raggedright Rules built for & \raggedright Where routes change\tabularnewline
\midrule
\raggedright SquareOne & \raggedright Pair $(s,t)$ & \raggedright On return to the source.\tabularnewline
\raggedright Multiple Trees & \raggedright Pair $(s,t)$ & \raggedright At a branch or on return to the source.\tabularnewline
\raggedright Checkpoint (staged) & \raggedright Pair $(s,t)$ & \raggedright At a checkpoint or on return to the source.\tabularnewline
\addlinespace[2pt]
\raggedright DetCirc & \raggedright Destination $t$ & \raggedright At the blocked tree edge.\tabularnewline
\raggedright DegreeMaxDAG & \raggedright Destination $t$ & \raggedright At a router with another eligible arc.\tabularnewline
\raggedright Fixed-order PRA & \raggedright Destination $t$ & \raggedright At a blocked outgoing arc, in fixed color order.\tabularnewline
\midrule
\raggedright CoF-Block, CoF & \raggedright Pair $(s,t)$ & \raggedright At a router with another eligible output. CoF merges permit new turns.\tabularnewline
\bottomrule
\end{tabular}}
\end{table}

A failed link can remove arcs from two directed trees. Chiesa et al.~\cite{chiesa2017} show that circular orders of spanning in-arborescences tolerate one or two failures at global edge connectivity two or three, respectively. Grafting~\cite{grafting2021} adds arcs within a DAG. PRA~\cite{babarczi2026} supplies the full source-specific arc-disjoint path count in Eulerian digraphs. Its authors study global and router-local color orders. Their experimental orders were unavailable, so we use a global ascending cycle. On nine networks we fixed the packing and shortest-branch injection rule and failed each link independently with probability $1/2$. Ascending, reverse and seeded orders delivered 65.57\%, 64.32\% and 64.95\% of the same 445,976 reachable trials.

Perfect resilience on the physical graph depends on the forwarding model~\cite{feigenbaum2012,foerster2022price}. Dai et al.~\cite{dai2023} cover any two fixed link failures preserving terminal connectivity with source matching. Bentert and Schmid~\cite{bentert2026} characterize when perfectly resilient destination-based tables exist. For given tables, verifying perfect resilience is coNP-complete even for skipping rules~\cite{bentert2026verify}. Our certificate exploits the face structure. The controller checks the rotation and its translation to rows once, then connectivity in the surviving stages decides delivery for a given outage. SyRep~\cite{syrep2024} synthesizes or repairs rules for a specified failure budget. Plinko~\cite{stephens2016plinko} compresses rules using a packet's ingress history. CoF\(-\) shares rules for ordered gateway pairs using the current incoming port.

\section{Evaluation}\label{sec:zoo}
Our experiments follow a repair from the controller to the forwarding plane. We first give each demand its own installation and measure delivery and route length on the same failures. We then time the construction of a destination's rules and ask how many destinations can use the router at once. Finally, we trace the installed walks on Open vSwitch and measure delivery when they share finite-capacity links.

\begin{table}[!htb]
\centering
\caption{Evaluation workload. The last two columns count demand--outage pairs whose endpoints remain connected after half the links fail, and give their share of all tested pairs in that family.}
\label{tab:workload}
{\footnotesize\setlength{\tabcolsep}{2.4pt}
\begin{tabular*}{\columnwidth}{@{\extracolsep{\fill}}lrrrr@{}}
\toprule
& & Ordered & \multicolumn{2}{c}{Reachable at 50\% loss}\\
Family & Graphs & demands & Trials & Share\\
\midrule
Topology Zoo & 219 & 314,270 & 1,920,650 & 19.1\%\\
CAIDA & 5 & 9,352 & 150,722 & 50.4\%\\
SNDlib & 4 & 5,024 & 59,042 & 36.7\%\\
Erd\H{o}s--R\'enyi & 100 & 245,000 & 7,483,270 & 95.4\%\\
Jellyfish & 200 & 490,000 & 15,571,792 & 99.3\%\\
\midrule
Total & 528 & 1,063,646 & 25,185,476 & 74.0\%\\
\bottomrule
\end{tabular*}}
\end{table}

\emph{Workload.}
We started with the 276 Topology Zoo snapshots~\cite{knight2011} in revision \href{https://github.com/mroughan/InternetTopologyZoo/tree/51118849b99534f01010d885d66321433a7eef9e}{\texttt{51118849}}. We removed loops, merged parallel links and retained isolated vertices before selecting the 219 connected cyclic graphs with at most 100 routers. These graphs contain 9,127 undirected adjacencies from 9,541 records. TopoHub~\cite{jurkiewicz2023topohub,caida2024itdk,orlowski2010} supplies five CAIDA router maps and four SNDlib network designs. The synthetic graphs have 50 routers each. The Erd\H{o}s--R\'enyi graphs are connected draws with edge probability 0.15, and each Jellyfish router has eight neighbors. All eleven policies installed for every ordered pair of distinct routers in these graphs (Table~\ref{tab:workload}).

\emph{Paired failures.}
At 10, 25 and 50\% link loss, we round the number of failed adjacencies to the nearest integer, with at least one failure. For each graph and rate we sample 32 distinct sets of that size uniformly, or enumerate all sets if fewer exist. Every policy and every demand on the graph sees the same sets. We count a trial as reachable if the endpoints remain connected in the surviving physical graph. At half loss this fraction ranges from 19.1\% on the Zoo to 99.3\% on Jellyfish. We therefore report results by family as well as over all reachable trials. These experiments measure response to outages of a given size. They assign no frequency to such outages in operation.

\emph{Forwarding policies.}
DegreeMaxDAG grafts unused arcs onto the released trees and gives a live link to the destination first priority. SquareOne used its repaired constructor on Uninett2010. The all-pairs study allowed PRA 60\,s per destination and 180\,s on retry. The cold-start study (Table~\ref{tab:provisioning-deadline}) allowed every policy 60\,s. Splitting, merging and augmentation each had 15\,s per demand. CoF-SP required a certified shortest feasible primary, with limits of 60\,s, 50,000 candidates and 500,000 prefix expansions. We use marked CoF-Block and CoF, and cyclic CoF+ and CoF-SP. Marking CoF preserved all successful walks and their lengths in the cyclic benchmark. Our primary budget is 64 physical transmissions from injection, counting returns. Linux uses 64 as the default initial IPv4 time to live (TTL)~\cite{linux-ip-ttl}. A packet may reach a repair with less TTL because each IP router decrements it on forwarding~\cite[Sec.~5.3.1]{rfc1812}.

\subsection{Delivery}\label{sec:physical-census}
How often can a controller protect a demand against \emph{every} failure set that leaves its endpoints connected? On the Topology Zoo, CoF-Block retained each block between successive gateways in full for 247,306 of 314,270 ordered demands (78.69\%). For these demands the delivery guarantee follows directly from Proposition~\ref{prop:chain}. All demands qualified on 119 snapshots, including 64 that are not outerplanar. For the other demands, CoF-Block retained a smaller support in at least one block. It still delivered on 91.60\% of their 499,292 reachable trials at half link loss, compared with 88.54\% for CoF and 69.15\% for DegreeMaxDAG. Across all 528 graphs, CoF-Block retained the full disjoint-path count at every stage. Only 51 of 857,926 ordered gateway pairs required a different packing from CoF's initial minimum-length packing.

\begin{table}[tb]
\centering
\caption{Delivery and residual stretch over 528 graphs. Delivery is the fraction of reachable trials delivered without a hop cutoff. Stretch is the mean over the trials delivered by all eleven policies at that loss rate. Each trial has equal weight within its column.}
\label{tab:zoo-del}
{\footnotesize\setlength{\tabcolsep}{2.0pt}\renewcommand{\arraystretch}{1.05}
\begin{tabular*}{\columnwidth}{@{\extracolsep{\fill}}lrrrrrr@{}}
\toprule
&\multicolumn{3}{c}{Delivery (\%)}&\multicolumn{3}{c}{Mean stretch ($\times$)}\\
\cmidrule(lr){2-4}\cmidrule(l){5-7}
Policy / link loss&10\%&25\%&50\%&10\%&25\%&50\%\\
\midrule
CoF-Block (marked) & 99.96 & 99.68 & 88.97 & 1.26 & 1.73 & 2.75\\
CoF & 99.94 & 99.62 & 88.33 & 1.27 & 1.81 & 2.86\\
CoF+ & 99.95 & 99.67 & 88.67 & 1.38 & 2.48 & 3.75\\
CoF-SP & 99.87 & 99.41 & 87.77 & 1.18 & 1.71 & 2.65\\
CoF$-$ & 98.05 & 94.18 & 66.38 & 1.14 & 1.46 & 1.52\\
\midrule
SquareOne & 95.45 & 91.38 & 63.94 & 1.10 & 1.30 & 1.28\\
Multiple Trees & 96.61 & 94.63 & 81.09 & 1.09 & 1.28 & 1.29\\
Checkpoint (staged) & 96.64 & 94.23 & 75.02 & 1.12 & 1.31 & 1.29\\
\midrule
DegreeMaxDAG & 98.01 & 96.08 & 78.22 & 1.37 & 1.57 & 1.69\\
DetCirc & 92.89 & 87.12 & 65.24 & 1.47 & 1.75 & 2.06\\
Fixed-order PRA & 96.70 & 92.49 & 66.69 & 1.43 & 1.94 & 2.03\\
\bottomrule
\end{tabular*}}
\end{table}

At half link loss, CoF-Block delivered 22,407,434 of 25,185,476 reachable trials (Table~\ref{tab:zoo-del}). Compared with CoF, this is a net gain of 161,998 arrivals. The two constructions choose different backup links. CoF itself delivered 703,126 trials that CoF-Block missed. CoF-Block's aggregate delivery exceeded CoF's in each family. CoF+ had the highest half-loss delivery on the five CAIDA maps (95.23\%, against 94.88\% for CoF-Block).

\begin{figure*}[t]
\centering
\includegraphics[width=.98\textwidth]{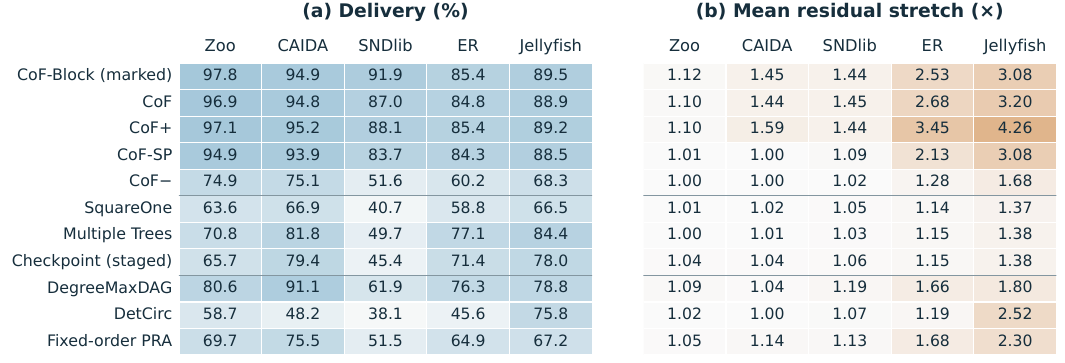}
\caption{Delivery and mean residual stretch at 50\% link loss. Each column pools trials within a topology family, with ER denoting the connected Erd\H{o}s--R\'enyi graphs. Delivery uses all physically reachable trials and allows unlimited hops. Within each family, stretch compares all policies on the same delivered packets.}
\label{fig:family-half-loss}
\end{figure*}

Figure~\ref{fig:family-half-loss} gives the policy comparisons within each family.  The synthetic graphs account for 91.5\% of the reachable trials at half loss. Without a hop cutoff, CoF-Block delivered 331,435 more of the 1,920,650 reachable Zoo trials than DegreeMaxDAG. Giving each of 150 Zoo network names equal weight after averaging its snapshots, CoF-Block's advantage was 8.23 percentage points over DegreeMaxDAG and 0.36 points over CoF. The latter difference had a paired 95\% interval of 0.23--0.51 points when resampling names and failure sets. A separately seeded sample gave 0.38 points (0.25--0.52).

\emph{Keeping the backup links fixed.}\label{sec:full-block-comparison}
To isolate the effect of permitting a new turn, we compared CoF before and after merging copies on the same 12,592 demands in nine networks~\cite{tapolcai2023dlcp}. Each network used the same 256 half-loss sets in both runs. Before merging, CoF missed 76,332 reachable trials. A path survived on its installed links in 47,721 of them. Merging recovered 36,532 arrivals by allowing a packet to cross between paths at a shared router (Fig.~\ref{fig:turn}). This recovered 76.55\% of the misses with a surviving installed path and 47.86\% of all reachable misses. Every pre-merge delivery was preserved.

\subsection{Stretch}\label{sec:big-stretch}
Stretch divides transmissions, including returns, by shortest surviving distance. With all links live, CoF-Block's mean over 1,063,646 ordered demands on 528 graphs was $1.083$ (CAIDA $1.031$, SNDlib $1.185$). We summed the installed stage hops per demand. On eight PRA networks~\cite{babarczi2026}, choosing a shortest feasible primary reduced mean intact stretch from $1.489$ (CoF) to $1.001$ (CoF-SP) over 60,154 demands. Table~\ref{tab:zoo-del} compares stretch on common deliveries, which represented 91.1\%, 81.2\%, and 36.8\% of reachable trials at increasing loss rates.

\begin{figure}[tb]
\centering
\includegraphics[width=\columnwidth]{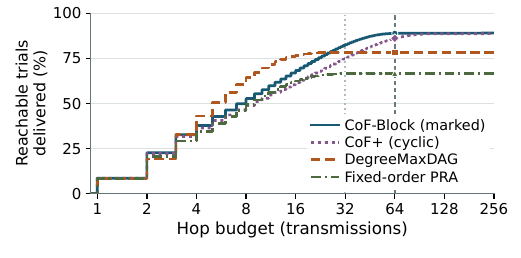}
\caption{Cumulative delivery among 25,185,476 physically reachable trials at 50\% link loss across 528 graphs. Each demand has its own installation. Markers give delivery by 64 transmissions, including returns. The lighter vertical line marks 32.}
\label{fig:hop-budget-cdf}
\end{figure}

At 25\% loss, CoF-Block and CoF+ delivered nearly the same fraction of reachable trials (99.68\% and 99.67\%). On common arrivals, their mean stretches were $1.73$ and $2.48$, respectively. At half loss, CoF-Block still delivered more (88.97\% versus 88.67\%) and used shorter routes on average ($2.75$ versus $3.75$). Multiple Trees had much shorter routes on those same trials ($1.29$), but delivered only 81.09\% of the reachable trials.

Figure~\ref{fig:family-half-loss} shows how detours vary by family. At half loss, CoF-Block's mean stretch was $1.12$ on the Zoo, $2.53$ on Erd\H{o}s--R\'enyi and $3.08$ on Jellyfish. The two synthetic families supplied 89.4\% of jointly delivered trials. On Jellyfish, Multiple Trees had shorter routes on those same trials ($1.38$) and delivered 84.4\% of reachable trials to CoF-Block's 89.5\%.

Across all families, CoF-Block delivered 88.88\% of reachable trials within 64 transmissions, CoF+ 86.07\%, DegreeMaxDAG 78.22\% and fixed-order PRA 66.69\% (Fig.~\ref{fig:hop-budget-cdf}). DegreeMaxDAG led both face walks at 16 hops. CoF-Block overtook it at hop 26 and CoF+ at hop 38, so a 32-hop cutoff reverses the ranking of CoF+ and DegreeMaxDAG. On the Zoo alone, CoF-Block already led DegreeMaxDAG at 16 hops (89.22\% versus 80.46\%). By hop 64 the corresponding rates were 97.81\% and 80.56\%.

Under single-router outages on the Zoo, 15,752,796 trials remained reachable with surviving endpoints. Without a hop limit, CoF-Block missed 3,117 of these trials and DegreeMaxDAG missed 155,817. CoF-Block delivered 14,036 more trials than CoF-SP by hop 64, whereas CoF-SP led by 2,958 at hop 32. Excluding the two Viatel snapshots, CoF-Block led at both cutoffs.

\subsection{Computation time}\label{sec:provisioning-deadline}
How soon can a controller protect a new destination? We timed eleven compilers on 1,800 matched Erd\H{o}s--R\'enyi draws ($p=0.15$), 200 at each size from 25 to 105 routers in steps of ten. Controller and switch measurements used Linux (WSL2) on a 24-core AMD Ryzen Threadripper PRO 9965WX (48 hardware threads, 256\,GiB RAM). A fresh process prepared the graph and encoded rules for all sources in the destination's component. We then verified delivery on the intact graph. Up to 18 single-threaded builds ran concurrently (60\,s and 4\,GiB per build). Each draw used the same core across policies. We retimed the 103 draws affected by heavy network interrupts on quiet cores for all policies.

\begin{figure*}[!t]
\centering
\includegraphics[width=\textwidth]{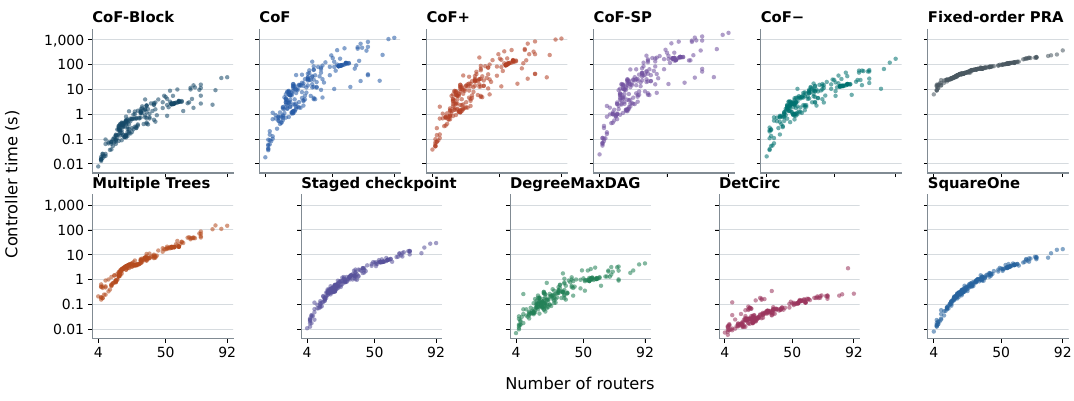}
\caption{Whole-network controller time on 219 Topology Zoo snapshots (4--92 routers). Each point gives construction and OpenFlow encoding time for all ordered pairs on one snapshot, before verification and switch installation. All eleven policies use the same snapshots and logarithmic time scale.}
\label{fig:zoo-controller-scatter}
\end{figure*}

\begin{table}[tb]
\centering
\caption{Time to the first complete destination program. The deadline columns count verified completions out of 1,800 draws per policy. Median times use the 800 draws on which all eleven compilers completed within 60\,s (25--65 routers).}
\label{tab:provisioning-deadline}
{\small\setlength{\tabcolsep}{3pt}
\begin{tabular*}{\columnwidth}{@{\extracolsep{\fill}}lrrr@{}}
\toprule
Compiler & By 10\,s & By 60\,s & Median (s)\\
\midrule
CoF-Block (marked) & 1,800 & 1,800 & 0.186\\
CoF & 597 & 1,183 & 5.06\\
CoF+ & 404 & 801 & 8.63\\
CoF-SP & 400 & 914 & 8.55\\
CoF\(-\) & 401 & 804 & 9.75\\
\midrule
SquareOne & 1,800 & 1,800 & 0.044\\
Multiple Trees & 1,800 & 1,800 & 0.067\\
Checkpoint (staged) & 1,800 & 1,800 & 0.109\\
\midrule
DegreeMaxDAG & 1,798 & 1,800 & 0.069\\
DetCirc & 1,800 & 1,800 & 0.023\\
Fixed-order PRA & 1,778 & 1,778 & 0.069\\
\bottomrule
\end{tabular*}}
\end{table}

Five compilers met the 10\,s deadline on every draw, and DegreeMaxDAG missed it twice (Table~\ref{tab:provisioning-deadline}). PRA returned 1,778 programs, all within 10\,s. CoF found a route for the selected source on every draw but timed out building 617 destination programs.

Preparing all destinations changes the comparison. CoF\(-\) builds one shared reference, whereas CoF constructs each pair separately. Across 524 of the 528 graphs (four earlier pilot graphs were excluded), median construction and encoding times were 71.7\,s for CoF\(-\) and 793.5\,s for CoF. CoF\(-\) finished first in 506 of these paired comparisons.

Each policy in Fig.~\ref{fig:zoo-controller-scatter} compiled 314,270 Zoo demands. CoF-Block took a median of 0.54\,s per network. The slowest build took 30.85\,s. At a given router count, SquareOne and fixed-order PRA show little variation. CoF times span a wider range. BREN and IIJ both have 37 routers and 1,332 ordered demands. CoF took 4.1\,s on BREN and 84.6\,s on IIJ, while PRA took about 69\,s on each. For PRA, the Zoo timer includes a separate constructor invocation and temporary working directory per destination, plus encoding. Table~\ref{tab:provisioning-deadline} calls the checked builder in process for one destination. Host load varied across sessions.

\section{Router fit and Open vSwitch forwarding}\label{sec:deployment}
\subsection{Which destinations fit together?}
Each router has 4,096 matches and 200 fast-failover buckets. A bucket specifies one candidate output. Matches can share a group when their ordered actions coincide. We use one-octet endpoint labels and count injection and exception matches, omitting the common egress rule. Hardware costs depend on the pipeline~\cite{chiesa2021purr}.

\begin{table}[tb]
\centering
\caption{Router state at 4,096 matches and 200 buckets per router. Zoo peaks are medians of the 219 graph maxima. Across 528 graphs we count full installations and their reachable trials delivered by hop 64 at 50\% link loss. Other graphs contribute zero.}
\label{tab:router-footprint}
{\footnotesize\setlength{\tabcolsep}{2.6pt}
\begin{tabular*}{\columnwidth}{@{\extracolsep{\fill}}lrrrr@{}}
\toprule
& \multicolumn{2}{c}{Median Zoo peak} & \multicolumn{2}{c}{Full installation fits}\\
\cmidrule(lr){2-3}\cmidrule(l){4-5}
Policy & Matches & Buckets & Graphs & Trials by hop 64\\
\midrule
CoF-Block (marked) & 3,231 & 326 & 91 & 248,707\\
CoF (marked) & 3,231 & 396 & 89 & 241,486\\
CoF+ & 3,492 & 294 & 89 & 214,053\\
CoF-SP & 3,478 & 355 & 86 & 204,402\\
CoF\(-\) & 233 & 94 & 142 & 553,125\\
\midrule
SquareOne & 1,001 & 212 & 104 & 211,059\\
Multiple Trees & 2,841 & 358 & 70 & 122,933\\
Checkpoint (staged) & 2,149 & 380 & 70 & 153,915\\
DegreeMaxDAG & 253 & 228 & 104 & 338,640\\
DetCirc & 253 & 18 & 242 & 1,486,480\\
Fixed-order PRA & 253 & 120 & 141 & 470,321\\
\bottomrule
\end{tabular*}}
\end{table}

DegreeMaxDAG, DetCirc and PRA have the same median Zoo peak of 253 matches, but their median peak bucket counts range from 18 to 228 (Table~\ref{tab:router-footprint}). In Abvt, marked CoF-Block uses at most five outputs per list on router~1. Serving all 23 network destinations requires 95 distinct lists and 418 buckets there.

We admit a destination when its rules for all sources fit alongside earlier admissions on every router. At 50\% loss and 200 buckets, ascending destination ID order gave CoF-Block 393,992 arrivals by hop 64 and CoF 389,106 (1.564\% and 1.545\% of reachable trials). On the Zoo they served 18.92\% and 18.68\%. Neither admitted a synthetic destination. Among the 377,835 reachable trials admitted by both, CoF-Block served 99.916\% and CoF 99.885\%. Admission accounted for 4,767 of CoF-Block's 4,886 additional arrivals.

Of the 314,270 offered Zoo demands, CoF-Block admitted 76,594 in ID order. The 74,331 that retained every intervening block give a simultaneous full-block guarantee for 23.65\% of offered demands.

On the 91 graphs where all CoF-Block destinations fit, CoF\(-\), fixed-order PRA and DetCirc also fit in full. At 50\% loss, CoF-Block served 248,707 reachable trials by hop 64 on those graphs, CoF\(-\) 238,666, PRA 224,750 and DetCirc 212,709. Across the full panel, DetCirc fit on 242 graphs and served the most trials (Table~\ref{tab:router-footprint}). Even counting only full installations, each of these three competitors exceeded the best partial admission for either marked walk over 18 orders (ID, cost and 16 random orders).

Increasing the allowance to 1,600 buckets gave CoF-Block 217 more destinations and 228,042 more timely arrivals than CoF in ID order. Jellyfish accounted for 204,421 of those arrivals. Neither walk admitted a synthetic destination through 800 buckets. CoF-Block led in timely arrivals for all 18 paired orders at every tested capacity.

\subsection{Forwarding paths and delivery under load}\label{sec:live-forwarding}
We installed marked CoF and CoF+ on 37 Open vSwitch~3.7.1 kernel switches using OpenFlow~1.3. On COST266 we traced all 1,332 ordered demands with zero, one or two of the 57 links down. After both ends confirmed each link state, we sent two probes per demand and repeated the campaign on fresh switches. All 17,625,024 probes followed their predicted paths to delivery or drop. Under two failures, CoF+ restored 56 demand--outage pairs that CoF missed. We separately replayed marked CoF-Block and marked CoF on all 47 reachable two-link trials where pruning was required and their predictions differed. CoF-Block alone delivered in 21 and CoF alone in 26. All 188 probes matched the predictions. With Berlin--Copenhagen and Berlin--Warsaw down, CoF reached Helsinki from Munich via Budapest--Krak\'ow. CoF-Block had omitted that link and returned to Munich.

\begin{figure}[tb]
\centering
\includegraphics[width=\columnwidth]{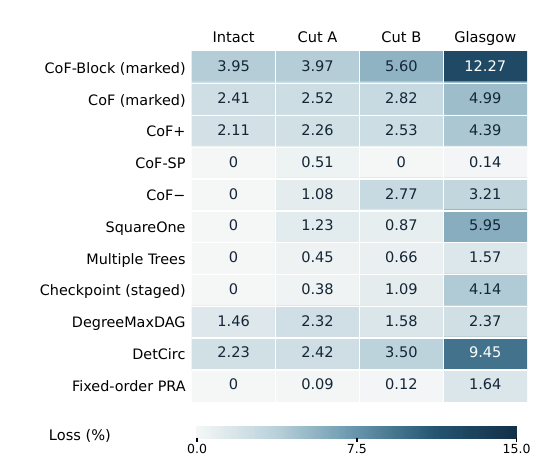}
\caption{Receiver loss on COST266 at 90\,Mb/s. Cells show the median percentage of all offered frames lost in three five-second runs. Cut A removes Frankfurt--Strasbourg and Strasbourg--Zurich. Cut B removes Barcelona--Seville and Bordeaux--Paris. The Glasgow stress case removes its links to Amsterdam and Birmingham.}
\label{fig:mininet-loss}
\end{figure}

\emph{Delivery under shared link capacity.}
We installed each of the eleven policies separately in Mininet~\cite{lantz2010mininet} and offered the same COST266 traffic matrix at 60 and 90\,Mb/s over 10\,Mb/s links with 24-frame queues. We tested the intact network, two prespecified outages (A and B), and Glasgow, the largest modeled peak-load increase for CoF-Block over CoF. All demands remained connected. With failures settled and a budget of 64 transmissions, all 58,608 low-load probe paths matched the independent decoder.

Even with all links up, CoF-Block's routes offered 11.98\,Mb/s to the busiest 10\,Mb/s direction at the higher rate. Four directions were over capacity, and queues dropped 3.90--3.98\% of frames across repeats (Fig.~\ref{fig:mininet-loss}). On cut A, CoF-Block delivered every frame at 60\,Mb/s but lost 3.97\% at 90\,Mb/s. PRA exhausted its forwarding choices for some demands, yet lost only 0.09\% and had no queue drops. CoF-SP delivered every frame on the intact network and on cut B in all three high-rate runs. Its median loss at Glasgow was 0.14\%. Routes that reach every destination at low load can still concentrate traffic on the same surviving links.

\section{Discussion}\label{sec:discussion}
\subsection{Which backup paths must the router preserve?}
At a router shared by two backup paths, the permitted turns determine whether a packet can join their surviving segments after a failure on each path.

If the gateways share a face in the full block, CoF-Block can use every surviving gateway connection. Otherwise, a support with $k$ disjoint paths protects against $k-1$ failures. Beyond this bound a single omitted link can matter, as it did for Munich--Helsinki on COST266.

For prescribed paths, CoF tests which port groups can merge while keeping the gateways cofacial. With the links fixed (Section~\ref{sec:physical-census}), merging preserved every earlier delivery and recovered almost half of the reachable trials previously missed. CoF+ adds unused links between paths. An added link can preserve connectivity through another outage, but the resulting walk can be longer.

\subsection{What does a delivered packet cost?}
CoF-SP keeps a shortest primary compatible with the required disjoint backups. On eight PRA networks this reduced mean intact stretch from $1.489$ for CoF to $1.001$.
Pooled delivery gives more weight to families that remain connected. At half loss, only 36.8\% of reachable trials contributed to common stretch. A hop deadline accounts for detours and misses together. Even short routes can concentrate traffic. Across 1,596 two-link outages with COST266 design demands, marked CoF-Block raised peak directional load by a median of 7.46\% relative to marked CoF. After Glasgow lost its Amsterdam and Birmingham links, both walks delivered every demand, but CoF-Block peaked on Birmingham--London and CoF on Dublin--London, a 37.24\% difference.

\subsection{How many demands can receive that service?}
On the Zoo, 78.69\% of offered demands obtained the full-block guarantee in isolation, but only 23.65\% obtained it simultaneously under ID-order admission with 4,096 matches and 200 buckets per router. Two matches can share a failover group when their ordered outputs agree. Changing even the first output may require another group at the busiest router.

CoF$-$ exploits this distinction by sharing rows among demands that cross the same gateways in the same direction. All destinations fit on 142 graphs, compared with 86--91 for the other four cofacial policies (Table~\ref{tab:router-footprint}). Shared rules thus extend coverage even as per-demand delivery falls.

\section{Future work}\label{sec:future-work}
\emph{Hybrid routing at selected gateways.}
A hybrid uses DetCirc to reach the entry gateway of a selected block. Cofacial rules guide the packet across the block to the exit gateway, where DetCirc resumes forwarding to the destination. Routers recognize the crossing from the original endpoints and incoming port. Several demands can thus share one repair per direction without changing the packet header.

Eight ordered SNDlib-France demands share a crossing. With six outside links live, reduced ordered binary decision diagrams cover all $2^{39}$ center-link failure patterns in both directions. Branch weights give each link an independent failure probability of 10\%, 25\%, or 50\%. Both hybrids preserved their standalone gateway walks. CoF+ delivered within 64 hops whenever the gateways remained connected. Its hybrid cut peak buckets from 7,327 to 134 (Fig.~\ref{fig:france-hybrid}). The CoF$-$ hybrid used 118 buckets and took shortest paths on common successes, but missed 11.63\% of reachable trials at half loss (Table~\ref{tab:france-hybrid-rates}).

\begin{center}
\begin{minipage}{\columnwidth}
\centering
\includegraphics[width=\linewidth]{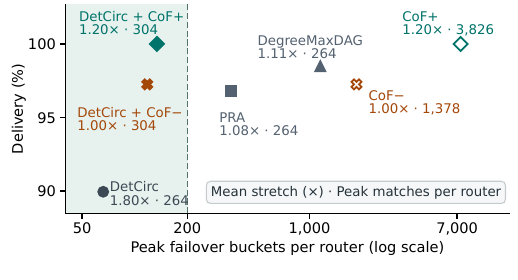}
\captionof{figure}{Gateway delivery at 25\% center-link loss on SNDlib-France. Labels give mean stretch on common deliveries and peak matches per router. Shading marks the 200-bucket budget.}
\label{fig:france-hybrid}
\smallskip
\captionof{table}{SNDlib-France. Delivery is conditional on reachability. Mean stretch uses trials delivered by all tested policies. Matches are per-router peaks under the pilot encoder.}
\label{tab:france-hybrid-rates}
\footnotesize
\begin{tabular*}{\linewidth}{@{\extracolsep{\fill}}l@{\hskip .4em}rr@{\hskip .45em}rrr@{\hskip .45em}r@{}}
\toprule
& \multicolumn{2}{c}{Delivery (\%)} & \multicolumn{3}{c}{Mean stretch} & Peak\\
Policy & 10\% & 50\% & 10\% & 25\% & 50\% & matches\\
\midrule
DetCirc & 98.12 & 77.80 & 1.909 & 1.797 & 1.619 & 264\\
PRA & 99.85 & 85.72 & 1.046 & 1.079 & 1.039 & 264\\
DegreeMaxDAG & 99.94 & 92.66 & 1.047 & 1.108 & 1.123 & 264\\
CoF+ & 100.00 & 100.00 & 1.063 & 1.200 & 1.412 & 3,826\\
CoF$-$ & 99.88 & 88.37 & 1.000 & 1.000 & 1.000 & 1,378\\
DetCirc + CoF+ & 100.00 & 100.00 & 1.063 & 1.200 & 1.412 & 304\\
DetCirc + CoF$-$ & 99.88 & 88.37 & 1.000 & 1.000 & 1.000 & 304\\
\bottomrule
\end{tabular*}
\end{minipage}
\end{center}

\emph{Which crossings should receive a repair?}
The two hybrids suggest different choices even for the same crossing. CoF+ protects delivery, while CoF$-$ uses fewer buckets and gives shorter routes on common successes. Extending this idea to several blocks raises a placement question. A repair helps a demand only if the packet can reach the entry gateway and continue beyond the exit. Its cost also depends on which entries it shares with other repairs. How should a controller choose both the crossings and their policies to protect end-to-end traffic within each router's budget?

\section{Conclusion}
A router shared by two backup paths can join their surviving segments after both paths break. CoF-Block chooses links that place successive gateways on a common face. CoF keeps prescribed paths by splitting routers into logical copies and merging copies where additional turns are possible. Every minimal support for three link-disjoint gateway paths admits a common face; four paths can preclude one. With fixed bidirectional failures detected at both ends, either marked walk delivers exactly when each installed stage connects its gateways. Where CoF-Block keeps every block, physical connectivity suffices.

On the Topology Zoo, 78.69\% of ordered demands obtained that guarantee in isolation. Across 528 graphs at 10\% link loss, CoF-Block missed 0.04\% of reachable trials without a hop cutoff, versus 1.99\% for DegreeMaxDAG. Its mean failure-free stretch was $1.083$. At the higher offered load, four directions exceeded capacity on intact COST266 and CoF-Block lost frames. The same forwarding rules can therefore deliver to every destination under light load yet overload a shared link. Open vSwitch reproduced the tested forwarding paths after the ports settled.

Table capacity changes the comparison. At half link loss, on the 91 graphs where all CoF-Block destinations fit, CoF-Block delivered 248,707 reachable trials within 64 hops, compared with 212,709 for DetCirc on those same graphs. DetCirc's smaller programs fit on 242 graphs and served 1,486,480 trials across the panel. Even with partial installations, the best of 18 CoF-Block admission orders served 408,842. CoF-Block can thus protect more traffic on a network that accommodates its rules, while sharing destination entries extends coverage to more networks under the same budget.

On SNDlib-France, eight demands shared a crossing that a hybrid could protect with 134 peak buckets. The eight transfers reuse one gateway pair. On a network with several candidate crossings, adding a repair at one router may leave too few buckets for another crossing. Choosing where a cofacial repair earns that space is a natural next question for hybrid routing.

\emph{Artifacts.}
The accompanying Lean formalization covers the eight numbered results in this paper.

\section*{AI Tool Usage}
Through OpenAI Codex, 6.2 Astra assisted with revisions throughout the manuscript and with the proof arguments in Section IV. Astra provided the Lean proofs. We also used Codex to develop evaluation and plotting code for Sections VII--VIII and to implement the gateway-failure analysis underlying Figure 11 and Table VII in Section X. For the latter experiment, the code computed delivery and stretch from the installed forwarding rules over all center-link failure patterns on SNDlib-France. Claude Fable 5.2 and Gemini 4 Neon provided editorial feedback on manuscript drafts.

\bibliographystyle{IEEEtran}
\bibliography{references}

@manual{linux-ip-ttl,
  author = {{Linux kernel documentation}},
  title = {{IP} Sysctl},
  note = {{IPv4} setting \texttt{ip\_default\_ttl}, accessed Dec. 1, 2026},
  url = {https://docs.kernel.org/networking/ip-sysctl.html}
}

@techreport{rfc1812,
  author = {Fred Baker},
  title = {Requirements for {IP} Version 4 Routers},
  institution = {IETF}, type = {RFC}, number = {1812}, month = jun, year = {1995},
  url = {https://www.rfc-editor.org/rfc/rfc1812}
}

@techreport{rfc5714,
  author = {Mike Shand and Stewart Bryant},
  title = {{IP} Fast Reroute Framework},
  institution = {IETF}, type = {RFC}, number = {5714}, year = {2010},
  url = {https://www.rfc-editor.org/rfc/rfc5714}
}

@techreport{rfc9855,
  author = {A. Bashandy and S. Litkowski and C. Filsfils and P. Francois and B. Decraene and D. Voyer},
  title = {Topology Independent Fast Reroute Using Segment Routing},
  institution = {IETF}, type = {RFC}, number = {9855}, month = oct, year = {2025},
  url = {https://www.rfc-editor.org/rfc/rfc9855}
}

@article{markopoulou2008,
  author = {Athina Markopoulou and Gianluca Iannaccone and Supratik Bhattacharyya and Chen-Nee Chuah and Yashar Ganjali and Christophe Diot},
  title = {Characterization of Failures in an Operational {IP} Backbone Network},
  journal = {IEEE/ACM Transactions on Networking},
  volume = {16}, number = {4}, pages = {749--762}, year = {2008},
}

@article{grosstucker2021embeddings,
  author = {Jonathan L. Gross and Thomas W. Tucker},
  title = {Enumerating Graph Embeddings and Partial-Duals by Genus and Euler Genus},
  journal = {Enumerative Combinatorics and Applications},
  volume = {1}, number = {1}, year = {2021}, note = {Art. S2S1},
}

@article{ford1956flow,
  author = {L. R. {Ford, Jr.} and D. R. Fulkerson},
  title = {Maximal Flow Through a Network},
  journal = {Canadian Journal of Mathematics},
  volume = {8}, pages = {399--404}, year = {1956},
}

@article{eppstein2018split,
  author = {David Eppstein and Philipp Kindermann and Stephen Kobourov and Giuseppe Liotta and Anna Lubiw and Aude Maignan and Debajyoti Mondal and Hamideh Vosoughpour and Sue Whitesides and Stephen Wismath},
  title = {On the Planar Split Thickness of Graphs},
  journal = {Algorithmica}, volume = {80}, number = {3},
  pages = {977--994}, year = {2018},
}

@inproceedings{tapolcai2023dlcp,
  author = {J{\'a}nos Tapolcai and P{\'e}ter Babarczi and Pin-Han Ho and Lajos R{\'o}nyai},
  title = {Resilient Routing Table Computation Based on Connectivity Preserving Graph Sequences},
  booktitle = {IEEE INFOCOM},
  pages = {1--10}, year = {2023},
}

@misc{caida2024itdk,
  author = {{CAIDA}},
  title = {The {CAIDA} Macroscopic Internet Topology Data Kit, August 2024},
  year = {2024},
  url = {https://www.caida.org/catalog/datasets/internet-topology-data-kit/release-2024-08/}
}

@article{jurkiewicz2023topohub,
  author = {Piotr Jurkiewicz},
  title = {{TopoHub}: A repository of reference {Gabriel} graph and real-world topologies for networking research},
  journal = {SoftwareX}, volume = {24}, pages = {101540}, year = {2023},
  note = {Topology release: TopoHub 1.5.1, \url{https://pypi.org/project/topohub/1.5.1/}},
}

@article{knight2011,
  author = {S. Knight and H. X. Nguyen and N. Falkner and R. Bowden and M. Roughan},
  title = {The {Internet Topology Zoo}},
  journal = {IEEE Journal on Selected Areas in Communications},
  volume = {29}, number = {9}, pages = {1765--1775}, year = {2011},
}

@article{orlowski2010,
  author = {S. Orlowski and R. Wess{\"a}ly and M. Pi{\'o}ro and A. Tomaszewski},
  title = {{SNDlib} 1.0---Survivable Network Design Library},
  journal = {Networks}, volume = {55}, number = {3},
  pages = {276--286}, year = {2010},
}

@inproceedings{feigenbaum2012,
  author = {Joan Feigenbaum and P. Brighten Godfrey and Aurojit Panda and Michael Schapira and Scott Shenker and Ankit Singla},
  title = {Brief Announcement: On the Resilience of Routing Tables},
  booktitle = {ACM Symposium on Principles of Distributed Computing (PODC)},
  year = {2012}, pages = {237--238},
}

@article{chiesa2017,
  author = {Marco Chiesa and Ilya Nikolaevskiy and Slobodan Mitrovi{\'c} and Andrei Gurtov and Aleksander M{\k a}dry and Michael Schapira and Scott Shenker},
  title = {On the Resiliency of Static Forwarding Tables},
  journal = {IEEE/ACM Transactions on Networking},
  year = {2017}, volume = {25}, number = {2}, pages = {1133--1146},
}

@inproceedings{dai2023,
  author = {Wenkai Dai and Klaus-Tycho Foerster and Stefan Schmid},
  title = {A Tight Characterization of Fast Failover Routing: Resiliency to Two Link Failures is Possible},
  booktitle = {ACM Symposium on Parallelism in Algorithms and Architectures (SPAA)},
  year = {2023}, pages = {153--163},
}

@inproceedings{foerster2021,
  author = {Klaus-Tycho Foerster and Juho Hirvonen and Yvonne-Anne Pignolet and Stefan Schmid and Gilles Tr{\'e}dan},
  title = {On the Feasibility of Perfect Resilience with Local Fast Failover},
  booktitle = {Symposium on Algorithmic Principles of Computer Systems (APOCS)},
  year = {2021}, pages = {55--69},
}

@inproceedings{schweiger2021,
  author = {Oliver Schweiger and Klaus-Tycho Foerster and Stefan Schmid},
  title = {Improving the Resilience of Fast Failover Routing: {TREE} (Tree Routing to Extend Edge disjoint paths)},
  booktitle = {ACM Symposium on Architectures for Networking and Communications Systems (ANCS)},
  year = {2021}, pages = {1--7},
}

@inproceedings{karamoussanlis2024,
  author = {Georgios Karamoussanlis and Stephanie Althoff and Erik {van den Akker} and Klaus-Tycho Foerster},
  title = {Analyzing Network Routing Resilience: A Hybrid Approach of Face and Tree Routing},
  booktitle = {International Workshop on Resilient Networks Design and Modeling (RNDM)},
  year = {2024}, pages = {1--7},
}

@inproceedings{bentert2026,
  author = {Matthias Bentert and Stefan Schmid},
  title = {Perfect Network Resilience in Polynomial Time},
  booktitle = {ACM Symposium on Theory of Computing (STOC)},
  year = {2026}, pages = {607--618},
  note = {Full version: \url{https://arxiv.org/abs/2602.03827v1}},
}

@article{bose2001,
  author = {Prosenjit Bose and Pat Morin and Ivan Stojmenovi{\'c} and Jorge Urrutia},
  title = {Routing with Guaranteed Delivery in Ad Hoc Wireless Networks},
  journal = {Wireless Networks},
  volume = {7}, number = {6}, pages = {609--616}, year = {2001},
}

@inproceedings{yang2014,
  author = {Baohua Yang and Junda Liu and Scott Shenker and Jun Li and Kai Zheng},
  title = {Keep Forwarding: Towards {K}-link Failure Resilient Routing},
  booktitle = {IEEE INFOCOM},
  year = {2014}, pages = {1617--1625},
}

@inproceedings{babarczi2026,
  author = {P{\'e}ter Babarczi and J{\'a}nos Tapolcai},
  title = {Perfect Routing Arborescences for Fast Reroute},
  booktitle = {IEEE INFOCOM},
  year = {2026}, pages = {1--10},
}

@article{chiesa2021survey,
  author  = {Marco Chiesa and Andrzej Kamisi{\'n}ski and Jacek Rak and G{\'a}bor R{\'e}tv{\'a}ri and Stefan Schmid},
  title   = {A Survey of Fast-Recovery Mechanisms in Packet-Switched Networks},
  journal = {IEEE Communications Surveys \& Tutorials},
  volume  = {23},
  number  = {2},
  pages   = {1253--1301},
  year    = {2021},
}

@inproceedings{foerster2022price,
  author    = {Klaus-Tycho Foerster and Juho Hirvonen and Yvonne-Anne Pignolet and Stefan Schmid and Gilles Tr{\'e}dan},
  title     = {On the Price of Locality in Static Fast Rerouting},
  booktitle = {IEEE/IFIP DSN},
  pages     = {215--226},
  year      = {2022},
}

@inproceedings{syrep2024,
  author    = {Csaba Gy{\"o}rgyi and Kim G. Larsen and Stefan Schmid and Ji{\v{r}}{\'\i} Srba},
  title     = {{SyRep}: Efficient Synthesis and Repair of Fast Re-Route Forwarding Tables for Resilient Networks},
  booktitle = {IEEE/IFIP DSN},
  pages     = {483--494},
  year      = {2024},
}

@inproceedings{dai2025dynamic,
  author    = {Wenkai Dai and Klaus-Tycho Foerster and Stefan Schmid},
  title     = {Fast Rerouting Against Dynamic Failures: 2-Resilience via Ear-Decomposition and Planarity},
  booktitle = {OPODIS 2025},
  series    = {LIPIcs},
  volume    = {361},
  pages     = {20:1--20:20},
  year      = {2026},
}

@inproceedings{casa2019,
  author    = {Klaus-Tycho Foerster and Yvonne-Anne Pignolet and Stefan Schmid and Gilles Tr{\'e}dan},
  title     = {{CASA}: Congestion and Stretch Aware Static Fast Rerouting},
  booktitle = {IEEE INFOCOM},
  pages     = {469--477},
  year      = {2019},
}

@inproceedings{grafting2021,
  author = {Klaus-Tycho Foerster and Andrzej Kamisi{\'n}ski and Yvonne-Anne Pignolet and Stefan Schmid and Gilles Tr{\'e}dan},
  title = {Grafting Arborescences for Extra Resilience of Fast Rerouting Schemes},
  booktitle = {IEEE INFOCOM},
  year = {2021}, pages = {1--10},
}

@techreport{onf2015openflow135,
  author      = {{Open Networking Foundation}},
  title       = {{OpenFlow} Switch Specification, Version 1.3.5},
  institution = {Open Networking Foundation},
  type        = {Technical Specification},
  number      = {ONF TS-023},
  month       = mar,
  year        = {2015},
  url         = {https://opennetworking.org/wp-content/uploads/2014/10/openflow-switch-v1.3.5.pdf}
}

@inproceedings{bonsai2019,
  author = {Klaus-Tycho Foerster and Andrzej Kamisi{\'n}ski and Yvonne-Anne Pignolet and Stefan Schmid and Gilles Tr{\'e}dan},
  title = {{Bonsai}: Efficient Fast Failover Routing Using Small Arborescences},
  booktitle = {IEEE/IFIP DSN},
  year = {2019}, pages = {276--288},
}

@inproceedings{wang2007fifr,
 author={Junling Wang and Srihari Nelakuditi},
 title={{IP} Fast Reroute with Failure Inferencing},
 booktitle = {Proc. ACM SIGCOMM Workshop on Internet Network Management},
 year={2007}, pages={268--273},
}

@inproceedings{stephens2016plinko,
 author={Brent Stephens and Alan L. Cox and Scott Rixner},
 title={Scalable Multi-Failure Fast Failover via Forwarding Table Compression},
 booktitle = {Proc. ACM SOSR},
 year={2016},
}

@inproceedings{motiwala2008splicing,
  author = {Murtaza Motiwala and Megan Elmore and Nick Feamster and Santosh Vempala},
  title = {Path Splicing},
  booktitle = {ACM SIGCOMM},
  year = {2008}, pages = {27--38},
}

@inproceedings{erlebach2009splicing,
  author = {Thomas Erlebach and Anna Mereu},
  title = {Path Splicing with Guaranteed Fault Tolerance},
  booktitle = {Proc. IEEE GLOBECOM},
  year = {2009}, pages = {1--6},
}

@article{chiesa2021purr,
  author = {Marco Chiesa and Roshan Sedar and Gianni Antichi and Michael Borokhovich and Andrzej Kamisi{\'n}ski and Georgios Nikolaidis and Stefan Schmid},
  title = {Fast {ReRoute} on Programmable Switches},
  journal = {IEEE/ACM Transactions on Networking},
  volume = {29}, number = {2}, pages = {637--650}, year = {2021},
}

@inproceedings{lor2010recycling,
  author = {Suksant Sae Lor and Raul Landa and Miguel Rio},
  title = {Packet Re-cycling: Eliminating Packet Losses due to Network Failures},
  booktitle = {Proc. ACM HotNets},
  year = {2010},
}

@inproceedings{karp2000gpsr,
  author = {Brad Karp and H. T. Kung},
  title = {{GPSR}: Greedy Perimeter Stateless Routing for Wireless Networks},
  booktitle = {Proc. ACM MobiCom},
  year = {2000},
  pages = {243--254},
}

@inproceedings{kranakis1999compass,
  author = {Evangelos Kranakis and Harvinder Singh and Jorge Urrutia},
  title = {Compass Routing on Geometric Networks},
  booktitle = {Canadian Conference on Computational Geometry (CCCG)},
  year = {1999},
  url = {https://www.cccg.ca/proceedings/1999/c46.pdf}
}

@inproceedings{braun2018dmrt,
  author = {Wolfgang Braun and Daniel Merling and Michael Menth},
  title = {Destination-Specific Maximally Redundant Trees: Design, Performance Comparison, and Applications},
  booktitle = {21st Conference on Innovation in Clouds, Internet and Networks and Workshops (ICIN)},
  year = {2018}, pages = {1--8},
}

@misc{bentert2026verify,
  author = {Matthias Bentert and Esra Ceylan-Kettler and Valentin H{\"u}bner and Stefan Schmid and Ji{\v{r}}{\'i} Srba},
  title = {Complexity of Perfect and Ideal Resilience Verification in Fast Re-Route Networks},
  howpublished = {arXiv:2601.03934},
  year = {2026},
  url = {https://arxiv.org/abs/2601.03934}
}

@inproceedings{lantz2010mininet,
  author = {Bob Lantz and Brandon Heller and Nick McKeown},
  title = {A Network in a Laptop: Rapid Prototyping for Software-Defined Networks},
  booktitle = {ACM HotNets},
  year = {2010}
}
\end{document}